\documentclass[
  aps,
  prb,
  reprint,
  superscriptaddress,
  amsmath,
  amssymb,
  longbibliography
]{revtex4-2}

\usepackage{graphicx}
\usepackage{dcolumn}
\usepackage{bm}
\usepackage{mathtools}
\usepackage{siunitx}
\usepackage{xcolor}
\usepackage{hyperref}

\graphicspath{{figures/}}

\begin{document}

\title{Open-quantum-system theory of superradiant crossovers in solid-state emitter arrays}

\author{David W. Facemyer}
\email{facemyer3@marshall.edu}
\affiliation{Department of Mathematics and Physics, Marshall University, Huntington, West Virginia 25755, USA}
\author{Nguyen Que Huong}
\email{nguyenh@marshall.edu}
\affiliation{Department of Mathematics and Physics, Marshall University, Huntington, West Virginia 25755, USA}

\date{\today}

\begin{abstract}
Observing collective emission in solid-state emitter arrays requires balancing subwavelength optical geometry against transition coherence. Here we connect these requirements through exact free-space density-matrix calculations for linear and compact arrays of four, six, and eight two-level emitters. By analyzing the concentration of radiative weight in the brightest collective channel and the initial emission-rate slope, we identify distinct radiative crossovers, including a multichannel superradiant interval within the six- and eight-emitter arrays studied. Mapping the boundaries onto the optical dot size and normalized surface gap decouples geometric accessibility from material-induced disorder. We show that while longer-wavelength PbSe dots permit larger physical separations than CdSe, representative room-temperature size distributions induce spectral mismatch far beyond the calculated disorder tolerance. In contrast, an experimentally motivated cryogenic O-band benchmark optimally combines favorable spacing with narrow linewidths: a compact six-dot array retains approximately  $82.5\%$ of its ideal excess peak enhancement under the adopted dephasing and static-mismatch stress test. These results quantify the coherence and geometric thresholds required for observable superradiant emission in finite solid-state emitter arrays.

\end{abstract}

\maketitle

\section{Introduction}
\label{sec:introduction}

Early studies of spontaneous emission showed that an ensemble of closely-spaced two-level emitters radiate very differently from a collection of independent sources once their separation becomes comparable or smaller than the optical wavelength. In this collective regime, shared coupling to a common quantized electromagnetic field mediates effective dipole-dipole interaction and establishes correlations among the emitters. As a result, the ensemble decays via collective eigenstates rather than independent channels, yielding enhanced emission rates and well-defined directional radiation characteristics. In the idealized fully coherent limit- where spatial phase variation and local dephasing are neglected- the radiated intensity scales as $N^2$ rather than linearly with the number of emitters (N), reflecting the constructive interference of the radiation from individual sources.

This collective enhancement of spontaneous emission, known as superradiance (SR), was first introduced by Dicke in his seminal work \cite{Dicke} and has since become a fundamental paradigm for understanding cooperative light--matter interactions. For an initially inverted ensemble with no macroscopic polarization- the regime considered here- the resulting cooperative spontaneous emission burst is historically distinguished as superfluorescence \cite{bonifacio1975}; throughout this work, we use the broader modern terminology of superradiance. While the idealized theoretical framework, commonly referred to as the Dicke model, describes the collective coupling of an ensemble of two-level emitters to a single shared common electromagnetic mode, its extension to free-space ensembles interacting via a continuum of radiation modes has been extensively studied in atomic, optical, and condensed-matter systems.

Semiconductor quantum dots (QDs) exhibit discrete, atom-like energy spectra as well as share many fundamental characteristics with atoms and are therefore widely regarded as artificial atoms. More broadly, few-emitter quantum-optical systems can exhibit strongly nonlinear functionality at the few-photon level, including experimentally demonstrated optical nonreciprocity in cavity-QED architectures \cite{yang2019}. Within this landscape, semiconductor QDs provide a particularly versatile platform for investigating cooperative emission in ensembles of quantum emitters \cite{parascandolo2005,scheibner2007,jahnke2016}. Indeed, superfluorescent emission has been experimentally observed in highly ordered lead-halide perovskite QD superlattices \cite{raino2018}. Crucially, their discrete excitonic transitions can serve as effective two-level optical emitters, while their nanoscale dimensions, spatial arrangement, and local dielectric environment can be engineered to tailor collective light-matter interfaces \cite{lodahl2015}.

Spectral inhomogeneity is a primary obstacle to achieving and sustaining collective emission in solid-state emitter ensembles. In cavity-QED architectures, dynamic modulation has been theoretically shown to enhance the effective cooperativity of the superradiant mode even in the presence of spectral disorder \cite{white2022}. However, in the absence of a shared cavity mode, free-space arrays must rely entirely on vacuum-mediated dipole-dipole interaction that decays rapidly with emitter separation and competes directly with inhomogeneous broadening. Determining the physical boundaries within which finite solid-state emitter arrays can sustain cooperative emission through free-space radiative coupling therefore constitutes a distinct and fundamental problem in open-quantum system dynamics.

Recent theoretical developments have enabled collective-emission calculations in much larger ordered emitter arrays by exploiting the underlying structure of their collective radiative modes. For instance, symmetry-based truncation schemes can retain the dominant superradiant (SR) modes while discarding strongly subradiant ones, substantially reducing the computational complexity of many-body open-quantum system dynamics \cite{holzinger2025symmetry}. Here we address the complementary finite-cluster regime, where the exact, untruncated density-matrix dynamics remain fully accessible. Rather than eliminating weakly radiating states, we use the spectral distribution of radiative weight across the collective decay eigenmodes to identify distinct dynamical emission regimes, translating these boundaries into quantitative physical bounds for semiconductor quantum-dot arrays.

\section{Model and numerical methods}
\label{sec:model}

\subsection{Emitters and geometry}

We consider a finite array of $N$ quantum-dot (QD) emitters in free space. Each QD is treated as an identical two-level system with ground state $|g_i\rangle$, excited state $|e_i\rangle$, transition frequency $\omega_0$, and transition dipole moment $\boldsymbol{\mu}_i=\mu\hat{\mathbf{u}}$ for all $i$, where $\hat{\mathbf{u}}$ specifies the common dipole orientation. The emitters are located at fixed positions $\mathbf{r}_i$. Within the point-dipole and Markov approximations, the electromagnetic vacuum mediates both coherent excitation exchange and collective radiative decay between spatially separated emitters.

\label{subsec:finite_cluster}

We consider two finite geometries with common nearest-neighbor spacing $a$: a linear chain and a compact rectangular cluster. The chain lies along $\hat{\mathbf{x}}$, with
\begin{equation}
    \mathbf{r}_i
    =
    ia\,\hat{\mathbf{x}},
    \qquad
    i=0,\ldots,N-1.
\end{equation}
For even $N$, the compact geometry consists of two rows along $\hat{\mathbf{y}}$ and $N/2$ columns along $\hat{\mathbf{x}}$,
\begin{equation}
    \mathbf{r}_{mn}
    =
    ma\,\hat{\mathbf{x}}
    +
    na\,\hat{\mathbf{y}},
\end{equation}
where $m=0,\ldots,N/2-1$ and $n=0,1$. The compact systems are therefore $2\times2$, $2\times3$, and $2\times4$ arrays for $N=4$, $6$, and $8$, respectively. The spatial origin is immaterial because the couplings depend only on relative positions.

Unless otherwise stated, all transition dipoles are aligned along $\hat{\mathbf{z}}$, perpendicular to the compact-array plane and to the chain axis. In-plane polarizations appropriate to the epitaxial O-band architecture are treated separately in Sec.~\ref{subsec:oband}.

We consider $N=4$, $6$, and $8$ clusters to establish the finite-size behavior. The $N=6$ system is subsequently used for the detailed material and experimental-feasibility analysis.

For a regular array with nearest-neighbor center-to-center spacing $a$, we define
\begin{equation}
    x_{\mathrm{nn}}
    =
    k_0a
    =
    \frac{2\pi a}{\lambda_0}.
\label{eq:xnn}
\end{equation}
At fixed geometry and dipole orientation, $x_{\mathrm{nn}}$ therefore determines the normalized free-space couplings. Systems with different physical length and energy scales can consequently possess identical dimensionless collective dynamics when they share the same $x_{\mathrm{nn}}$.

\subsection{Collective dynamics and emission diagnostics}

After tracing over the electromagnetic field, the reduced density matrix $\rho$ of the QD array evolves according to the Lindblad master equation \cite{lindblad1976,lehmberg1970a},
\begin{align}
    \frac{d\rho}{dt}
    =&
    -\frac{i}{\hbar}[H,\rho]\nonumber\\
    &+
    \frac{1}{2}\sum_{i,j=1}^N
    \Gamma_{ij}
    \left(
        2\sigma_j^{-}\rho\sigma_i^{+}
        -
        \sigma_i^{+}\sigma_j^{-}\rho
        -
        \rho\sigma_i^{+}\sigma_j^{-}
    \right),
\label{eq:master}
\end{align}
with
\begin{equation}
    H
    =
    \hbar\sum_{i=1}^N
    \Delta_i\sigma_i^{+}\sigma_i^{-}
    +
    \hbar\sum_{i\neq j}
    \Omega_{ij}\sigma_i^{+}\sigma_j^{-}.
\label{eq:hamiltonian}
\end{equation}
Here, $\sigma_i^{+}=|e_i\rangle\langle g_i|$ and $\sigma_i^{-}=|g_i\rangle\langle e_i|$, while $\Delta_i$ denotes a site-dependent angular-frequency detuning from the nominal transition frequency. Homogeneous arrays have $\Delta_i=0$.

It is convenient to define the dimensionless collective decay matrix
\begin{equation}
    \mathsf{G}_{ij}
    =
    \frac{\Gamma_{ij}}{\Gamma_0},
\end{equation}
for which $\mathsf{G}_{ii}=1$. Let $g_\alpha$ denote its eigenvalues; the corresponding physical collective decay rates are $\gamma_\alpha=\Gamma_0g_\alpha$. Unless otherwise stated, the array is initialized in the fully inverted product state
\begin{equation}
    \rho(0)
    =
    |E\rangle\langle E|,
    \qquad
    |E\rangle
    =
    |e_1e_2\cdots e_N\rangle .
\label{eq:initial}
\end{equation}
We express time in units of the isolated-emitter lifetime, $\tau=\Gamma_0t$, and characterize the emission through the normalized total photon-emission rate
\begin{equation}
    D(\tau)
    =
    \frac{I(\tau)}{N\Gamma_0}
    =
    \frac{1}{N}
    \sum_{i,j}
    \mathsf{G}_{ij}
    \left\langle
        \sigma_i^{+}\sigma_j^{-}
    \right\rangle .
\label{eq:D}
\end{equation}
Independent emitters satisfy $D(0)=1$ and subsequently decay exponentially. A finite-time collective enhancement is characterized by $D_{\mathrm{peak}}>1$.

The fully inverted initial state also permits an exact short-time diagnostic of collective emission \cite{robicheaux2021,masson2022,rubiesbigorda2023}. In the present normalization, as derived in Appendix~\ref{app:initial_slope},
\begin{equation}
    S_0
    \equiv
    \left.
        \frac{dD}{d\tau}
    \right|_{\tau=0}
    =
    \frac{
        \mathrm{Tr}(\mathsf{G}^{2})-2N
    }{N}.
\label{eq:initial_slope}
\end{equation}
Thus a positive initial slope requires $\mathrm{Tr}(\mathsf{G}^{2})>2N$. This diagnostic depends only on the collective dissipative coupling matrix at the initial time. The coherent interaction $\Omega_{ij}$ does not contribute to $S_0$, although it generally modifies the subsequent evolution and the finite-time peak.

Since $\mathsf{G}_{ii}=1$,
\begin{equation}
    \sum_{\alpha=1}^{N}g_\alpha
    =
    \operatorname{Tr}(\mathsf{G})
    =
    N.
\end{equation}
We characterize the concentration of radiative strength in the brightest collective channel by
\begin{equation}
    b_{\max}
    =
    \frac{g_{\max}}{N}
    =
    \frac{\gamma_{\max}}{N\Gamma_0}.
\label{eq:bmax}
\end{equation}
Thus $b_{\max}$ is the fraction of the total collective radiative weight carried by the brightest decay channel. For $N$ independent emitters, all $g_\alpha=1$ and therefore $b_{\max}=1/N$. In the ideal Dicke limit \cite{Dicke}, the radiative weight can approach concentration in a single channel, for which $b_{\max}\rightarrow1$.

The exact initial-slope condition together with Eq.~(\ref{eq:bmax}) is used to distinguish three finite-cluster emission regimes,
\begin{equation}
\begin{array}{lll}
    S_0>0,\quad b_{\max}>1/2
    &:&
    \text{bright-dominated SR},
    \\[4pt]
    S_0>0,\quad b_{\max}\leq1/2
    &:&
    \text{multichannel SR},
    \\[4pt]
    S_0\leq0
    &:&
    \text{non-burst regime}.
\end{array}
\label{eq:regime_classification}
\end{equation}
The condition $S_0=0$ marks the loss of an initially increasing emission rate for the fully inverted state. In contrast, $b_{\max}=1/2$ is a spectral crossover used here to distinguish single-channel-dominated from multichannel collective decay; it is not a thermodynamic phase boundary. We emphasize that ``multichannel'' here refers to the participation of multiple spatial collective decay eigenmodes of the same two-level-emitter transition. This is distinct from recent work on multichannel Dicke superradiance in multilevel emitters, where separate internal decay branches couple collectively to distinct reservoir channels \cite{holzinger2025}.

The full master equation retaining both $\Gamma_{ij}$ and $\Omega_{ij}$ is propagated to obtain $D(\tau)$. The regime classification itself is determined from the collective decay spectrum and the exact initial slope, while $D_{\mathrm{peak}}$ quantifies the resulting finite-time enhancement including coherent exchange.

To compare the peak enhancement with the ideal collective limit at the same $N$, we define
\begin{equation}
    \eta_D
    =
    \frac{
        D_{\mathrm{peak}}-1
    }{
        D_{\mathrm{peak}}^{\mathrm{Dicke}}(N)-1
    }.
\label{eq:etaD}
\end{equation}
Thus $\eta_D=0$ corresponds to no peak enhancement above the initial independent-emitter rate, whereas $\eta_D=1$ corresponds to the ideal Dicke peak at the same emitter number.

The explicit free-space couplings are specified in Appendix~\ref{app:free_space_couplings}. The geometries and disorder/dephasing conventions are specified in this section; the material conversions and O-band benchmark are detailed in Secs.~\ref{sec:materials} and \ref{subsec:oband}, and Appendix~\ref{subsec:oband_methods}.

\subsection{Static disorder, pure dephasing, and numerical propagation}

\label{subsec:disorder_methods}

Static spectral inhomogeneity is introduced through the site detunings $\Delta_i$ in Eq.~(\ref{eq:hamiltonian}). We characterize the disorder by the RMS angular-frequency width $\sigma_\Delta$ and report its strength in units of the isolated radiative rate, $\sigma_\Delta/\Gamma_0$.

For each realization, independent Gaussian random variables are recentered and rescaled so that the resulting detunings satisfy
\begin{equation}
    \frac{1}{N}\sum_i\Delta_i=0,
    \qquad
    \left(
        \frac{1}{N}
        \sum_i\Delta_i^2
    \right)^{1/2}
    =
    \sigma_\Delta .
\label{eq:disorder_width}
\end{equation}
Thus every realization has exactly the specified zero mean and RMS width rather than these conditions holding only in the ensemble average. The detunings are static during each evolution, and $\Gamma_{ij}$ and $\Omega_{ij}$ are retained at the nominal transition frequency $\omega_0$.

For each nonzero disorder strength, the exact dynamics are averaged over 24 independent six-emitter disorder realizations. The same standardized zero-mean, unit-RMS disorder patterns are used when comparing different values of $\sigma_\Delta$, so that changing $\sigma_\Delta$ scales the magnitude of a fixed ensemble rather than changing its statistical sampling. Robustness is quantified by the retained fraction of the ideal excess peak enhancement,
\begin{equation}
    \mathcal{R}
    =
    \frac{
        \eta_D(\sigma_\Delta)
    }{
        \eta_D(0)
    }.
\end{equation}
The disorder strengths at which $50\%$ and $10\%$ of the ideal excess peak remain are obtained from the disorder-dependent ensemble-averaged enhancement.

Homogeneous pure dephasing is included through the local Lindblad term
\begin{equation}
    \mathcal{L}_{\phi}[\rho]
    =
    \gamma_{\phi}
    \sum_i
    \left(
        2n_i\rho n_i
        -
        n_i\rho
        -
        \rho n_i
    \right),
\label{eq:pure_dephasing}
\end{equation}
where $n_i=\sigma_i^{+}\sigma_i^{-}$. Equivalently, the corresponding collapse operator on site $i$ is $\sqrt{2\gamma_\phi}\,n_i$. With this convention, $\gamma_\phi=1/T_\phi$ is the pure-dephasing contribution to the optical-coherence decay rate,
\begin{equation}
    \frac{1}{T_2}
    =
    \frac{\Gamma_0}{2}
    +
    \gamma_\phi ,
\end{equation}
and the homogeneous angular-frequency FWHM is
\begin{equation}
    \Gamma_{\mathrm{hom}}
    =
    \Gamma_0
    +
    2\gamma_\phi .
\label{eq:homogeneous_linewidth}
\end{equation}

All $N=4$, $6$, and $8$ dynamical results are obtained from the full finite-dimensional density-matrix evolution without mean-field, cumulant, or other many-body closure approximations.

\section{Collective-emission regimes in finite arrays}
\label{sec:results}

\subsection{Finite-cluster spectral crossovers}
\label{subsec:finite_cluster_results}

\begin{figure*}[tbp]
    \centering
    \includegraphics[width=.82\textwidth]
    {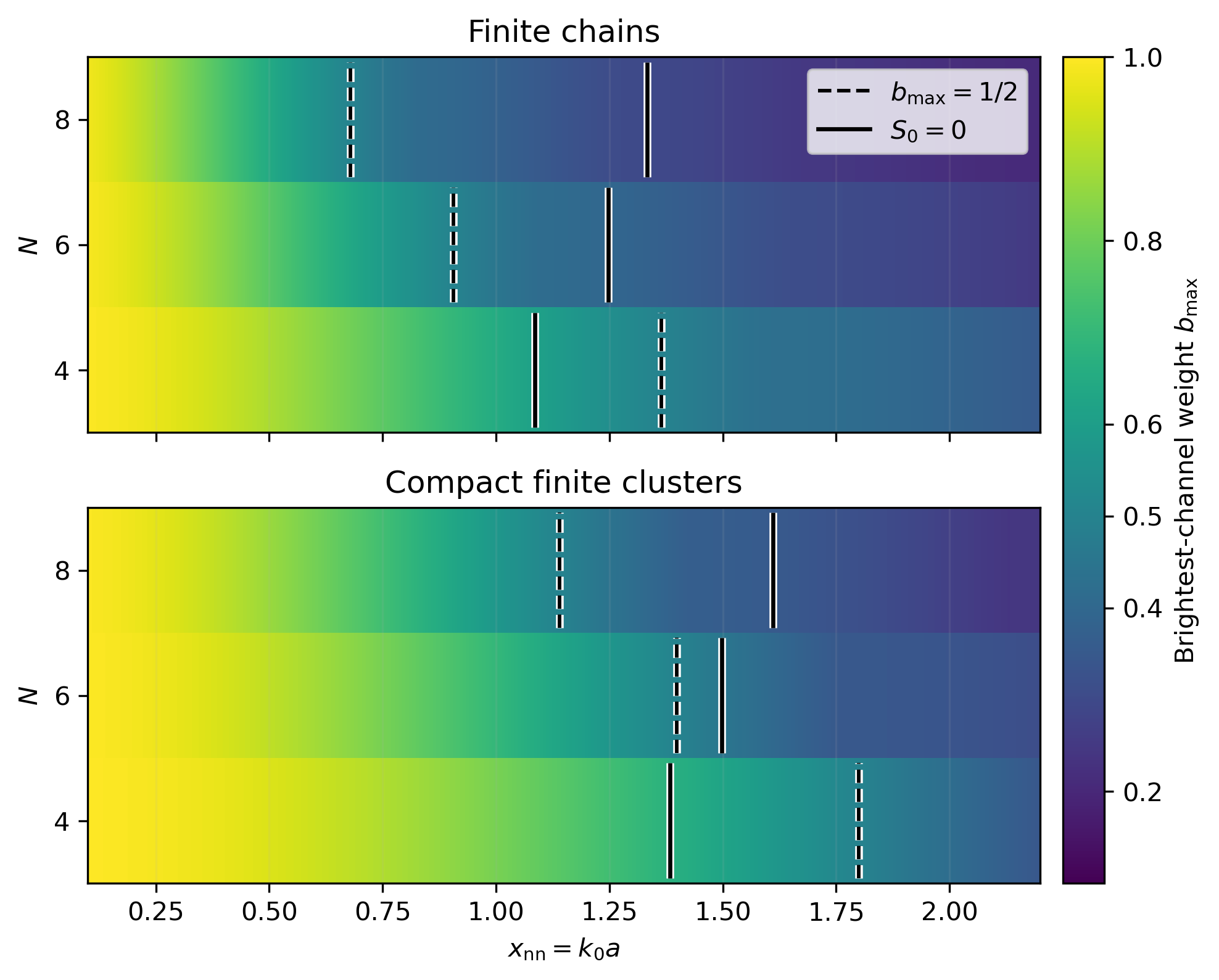}
    \caption{Finite-cluster collective-emission landscape for linear chains and compact rectangular arrays with $N=4$, $6$, and $8$. Color denotes the brightest-channel radiative weight $b_{\max}$. Each horizontal band corresponds to one discrete emitter number; no interpolation in $N$ is implied. Dashed curves mark the bright-channel crossover $b_{\max}=1/2$, while solid curves mark the loss of an initially increasing emission rate, $S_0=0$.}
\label{fig:regimes}
\end{figure*}

We first examine how the collective-emission behavior evolves with emitter spacing and cluster geometry for $N=4$, $6$, and $8$. Figure~\ref{fig:regimes} shows the brightest-channel radiative weight $b_{\max}$ together with the two collective-emission boundaries as a function of the dimensionless nearest-neighbor separation $x_{\mathrm{nn}}$. At sufficiently small separations, both the linear and compact arrays are dominated by a single bright collective decay channel ($b_{\max}>1/2$) and exhibit a positive initial emission-rate slope ($S_0>0$). Increasing $x_{\mathrm{nn}}$ redistributes the radiative weight among multiple collective channels for the $N=6$ and $8$ arrays and eventually removes the initially increasing emission rate altogether.

For the linear chain, the $N=4$ array reaches the burst-loss condition $S_0=0$ at $x_{\mathrm{nn}}\simeq1.086$, while the brightest collective channel still satisfies $b_{\max}>1/2$. The bright-channel crossover does not occur until the larger separation $x_{\mathrm{nn}}\simeq1.364$. Consequently, the $N=4$ chain passes directly from the bright-dominated regime to the non-burst regime without an intermediate multichannel superradiant region.

By $N=6$, however, the bright-channel crossover occurs at $x_{\mathrm{nn}}\simeq0.906$, while the positive initial slope persists until $x_{\mathrm{nn}}\simeq1.248$. The $N=6$ chain therefore exhibits the full sequence from bright-dominated to multichannel superradiance and finally to the non-burst regime. For $N=8$, the corresponding boundaries shift to approximately $x_{\mathrm{nn}}\simeq0.679$ and $1.333$, respectively, producing an even broader multichannel interval.

A similar progression occurs in the compact arrays, although the boundaries are shifted to larger optical separations. The $N=4$ compact cluster loses its positive initial slope at $x_{\mathrm{nn}}\simeq1.383$, before reaching the $b_{\max}=1/2$ crossover at $x_{\mathrm{nn}}\simeq1.800$. In contrast, the $2\times3$ ($N=6$) array crosses $b_{\max}=1/2$ at $x_{\mathrm{nn}}\simeq1.399$ and retains a positive initial slope until $x_{\mathrm{nn}}\simeq1.498$. For the $2\times4$ ($N=8$) array, the corresponding boundaries occur at approximately $x_{\mathrm{nn}}\simeq1.141$ and $1.611$.

These results show that compact geometry generally preserves collective emission to larger nearest-neighbor separations than the linear chain, consistent with the stronger persistence of Dicke superradiance found for higher-dimensional ordered emitter arrays \cite{sierra2022}. They also identify $N=6$ as the smallest emitter number considered here for which both geometries display all three regimes. We therefore use $N=6$ as the representative finite cluster in the detailed dynamical and material-specific analysis that follows.

\subsection{Representative emission dynamics}

\begin{figure*}[tbp]
\centering
\includegraphics[width=.84\textwidth]{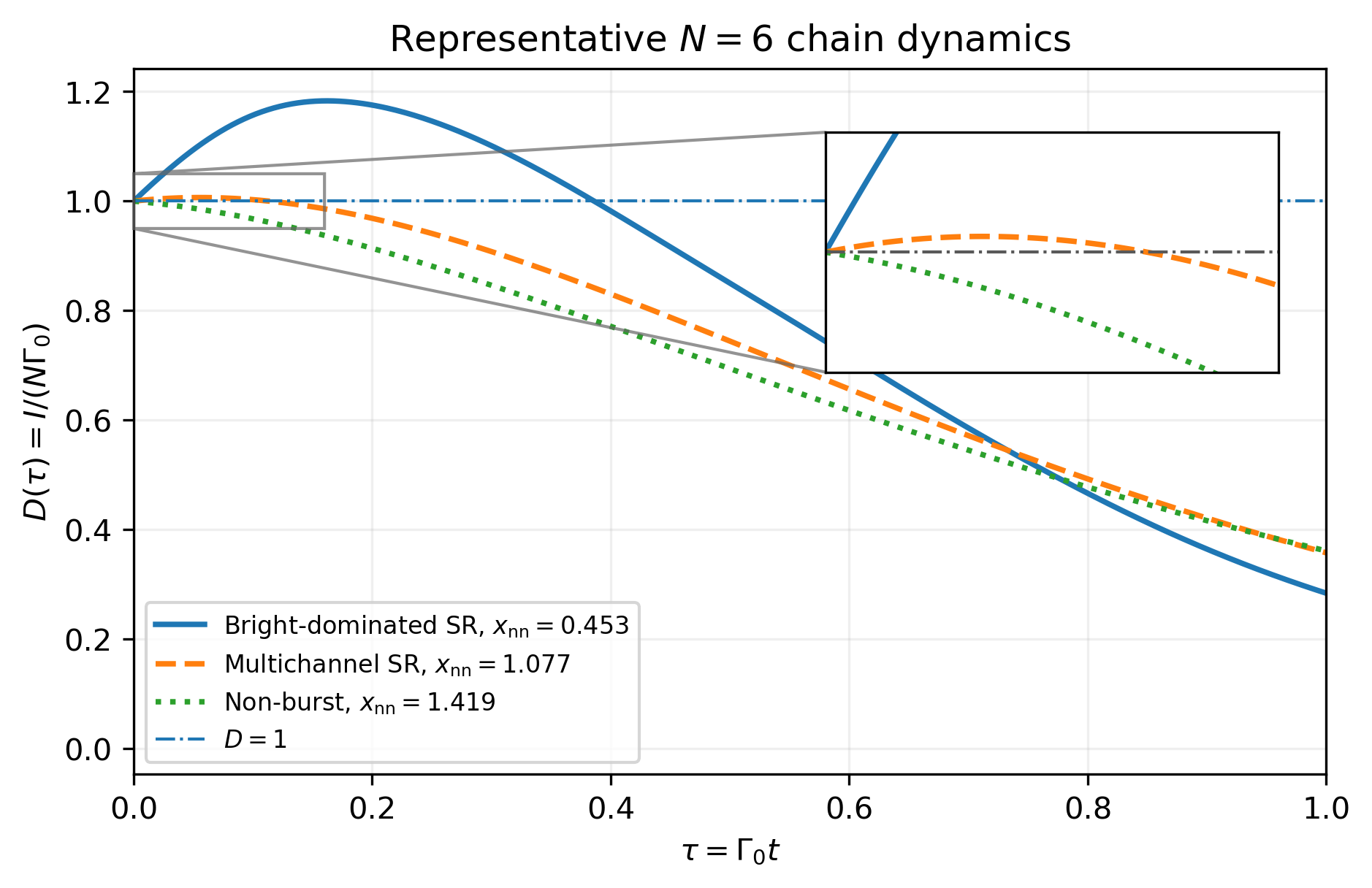}
\caption{Representative exact emission dynamics for a generic $N=6$ linear chain in the bright-dominated, multichannel, and non-burst regimes. The curves show the normalized emission rate $D(\tau)=I/(N\Gamma_0)$ as a function of dimensionless time $\tau=\Gamma_0t$ for three representative values of $x_{\mathrm{nn}}$.}
\label{fig:generic_dynamics}
\end{figure*}

To illustrate how these classifications appear in the full dynamics, we examine representative $N=6$ chain configurations from each regime. Figure~\ref{fig:generic_dynamics} shows the normalized emission rate $D(\tau)$ for $x_{\mathrm{nn}}=0.453$, $1.077$, and $1.419$, corresponding to the bright-dominated, multichannel, and non-burst regimes, respectively.

The representative dynamics confirm the behavior inferred from the finite-cluster landscape. In the bright-dominated case, the emission rate rises rapidly above its initial value and produces a clear finite-time maximum. After crossing into the multichannel regime, the initial slope remains positive but the resulting enhancement is much weaker as the radiative weight is distributed among multiple collective decay channels. Beyond the burst-loss boundary, the emission rate decreases immediately from $D(0)=1$, and no finite-time enhancement remains in this representative propagated configuration.

These results also distinguish the roles of the two regime diagnostics. The condition $b_{\max}=1/2$ marks a redistribution of radiative weight and does not by itself eliminate cooperative enhancement. A positive initial slope can persist after single-channel dominance is lost, giving rise to the multichannel regime. In contrast, crossing $S_0=0$ removes the initially increasing emission rate. The full Lindblad dynamics, which retain both $\Gamma_{ij}$ and $\Omega_{ij}$, therefore support the regime structure identified from the collective decay matrix while providing the finite-time magnitude of the emission enhancement.

Quantitatively, the representative bright-dominated, multichannel, and non-burst points have initial slopes $S_0=2.076$, $0.240$, and $-0.188$, respectively. Their corresponding peak emission rates are $D_{\mathrm{peak}}=1.183$ at $\tau_{\mathrm{peak}}=0.163$, $D_{\mathrm{peak}}=1.007$ at $\tau_{\mathrm{peak}}=0.055$, and $D_{\mathrm{peak}}=1.000$ at $\tau_{\mathrm{peak}}=0$.

\section{Finite-size extension of initial cooperative emission}

\label{subsec:chain_size_growth}

\begin{figure}[tbp]
\centering
\includegraphics[width=.96\columnwidth]{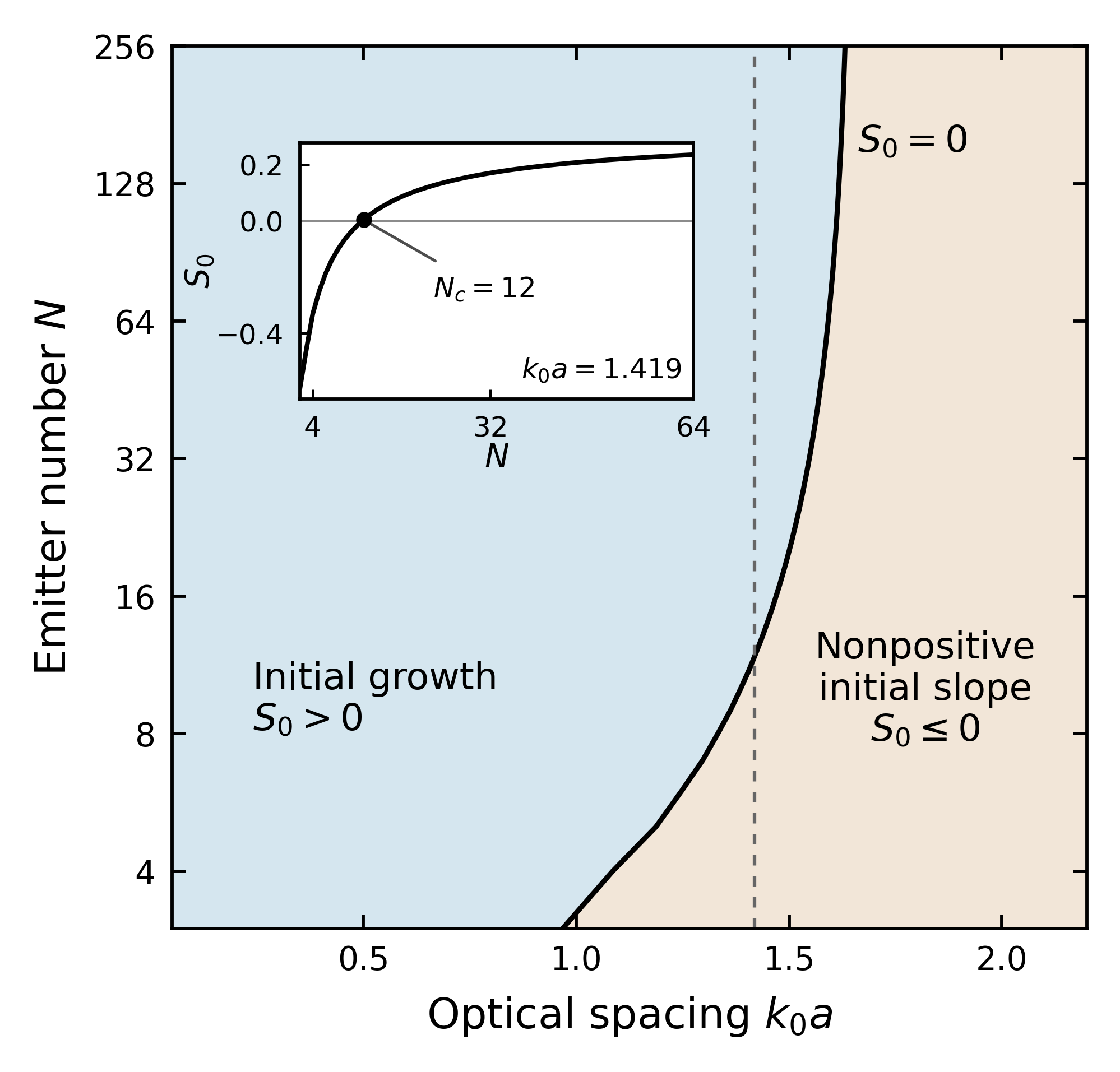}
\caption{Finite-size dependence of initial collective emission in a uniform chain with transverse dipoles. Shading distinguishes positive and nonpositive initial emission slopes. The solid line connects the calculated integer-$N$ boundaries $S_0=0$; it is a visual guide rather than a thermodynamic phase boundary. The dashed line selects $k_0a=1.419$. Inset: the initial slope at this fixed spacing, with $N_c=12$ denoting the first integer emitter number with $S_0>0$. These calculations determine initial growth, not the subsequent large-$N$ peak height.}
\label{fig:chain_size_growth}
\end{figure}

The initial-growth diagnostic extends beyond the emitter numbers accessible to the full density-matrix calculations presented here. For a uniform chain with transverse dipoles at fixed nearest-neighbor optical spacing, pair counting gives $S_0=-1+2\sum_{m=1}^{N-1}(1-m/N)G_m^2$, where $G_m$ is the normalized radiative coupling across $m$ lattice spacings. Figure~\ref{fig:chain_size_growth} maps the resulting initial-growth boundary through $N=256$. At $x_{\mathrm{nn}}=1.419$, the slope is negative for $N=6$ and $8$ but first becomes positive at $N=12$. Extending the chain can therefore enable initial cooperative enhancement at a spacing unfavorable for smaller arrays. These results extend the established initial-slope criterion \cite{robicheaux2021,masson2022}; they do not calculate the subsequent large-$N$ peak magnitude.

\section{Material mapping and colloidal coherence constraints}
\label{sec:materials}

\subsection{Optical-size and surface-gap coordinates}

\label{subsec:design_methods}

For a QD of diameter $d$ separated from its nearest neighbor by a surface-to-surface gap $s$, the center-to-center spacing is $a=d+s$. Defining the optical dot size
\begin{equation}
    q
    =
    k_0d
\end{equation}
and normalized surface gap
\begin{equation}
    \zeta
    =
    \frac{s}{d},
\end{equation}
the nearest-neighbor optical separation becomes
\begin{equation}
    x_{\mathrm{nn}}
    =
    k_0a
    =
    q(1+\zeta)
    =
    k_0d
    \left(
        1+\frac{s}{d}
    \right).
\label{eq:design_mapping}
\end{equation}
This mapping allows a boundary determined as a function of $x_{\mathrm{nn}}$ to be represented directly in the physical QD design plane $(k_0d,s/d)$. In particular, any fixed-$x_{\mathrm{nn}}$ contour obeys
\begin{equation}
    \frac{s}{d}
    =
    \frac{x_{\mathrm{nn}}}{k_0d}
    -1.
\end{equation}

\subsection{CdSe and PbSe material parameters}

\label{subsec:material_methods}

To connect the dimensionless design landscape to colloidal QDs, we use published room-temperature first-exciton sizing relations for CdSe and PbSe. For CdSe, the empirical sizing curve of Yu \textit{et al.} \cite{yu2003} relates the first-exciton wavelength $\lambda_X$ in nm to the QD diameter $d$ in nm according to
\begin{equation}
\begin{split}
    d
    ={}&
    1.6122\times10^{-9}\lambda_X^4
    -
    2.6575\times10^{-6}\lambda_X^3
    \\
    &+
    1.6242\times10^{-3}\lambda_X^2
    -
    0.4277\lambda_X
    +
    41.57 .
\end{split}
\label{eq:cdse_sizing}
\end{equation}
We numerically invert this relation to obtain $\lambda_X(d)$.

For PbSe, we use the size-dependent first-exciton relation reported in Ref.~\cite{kyobe2016},
\begin{equation}
    E_X(d)
    =
    0.28
    +
    \frac{1}{
        0.016d^2+0.209d+0.45
    }
    \quad \mathrm{eV},
\label{eq:pbse_sizing}
\end{equation}
with $d$ in nm. The corresponding wavelength is $\lambda_X=hc/E_X$. The material overlays are evaluated over $d=3.4$--$6.0~\mathrm{nm}$.

The radiative normalization is inferred using each source's oscillator-strength convention. For CdSe, we retain the measured emission oscillator strength $f_{\mathrm{CdSe}}^{(L)}=0.69$ and the rate relation used by Leistikow \textit{et al.}, Eq.~(6) of Ref.~\cite{leistikow2009}. For PbSe, Moreels \textit{et al.} report a band-edge absorption oscillator strength $f_{\mathrm{PbSe}}^{\mathrm{band}}\simeq3.35d$, with $d$ in nm, and use the 64-fold band-edge exciton degeneracy to relate absorption and effective emission strengths \cite{moreels2009}. Following that prescription, we take
\begin{equation}
f_{\mathrm{PbSe}}^{(M)}=\frac{3.35d}{64}.
\label{eq:pbse_fosc}
\end{equation}

The formal vacuum rates obtained from the respective source relations are
\begin{equation}
\begin{aligned}
\Gamma_{0,\mathrm{CdSe}}&=\frac{e^2\omega_0^2f_{\mathrm{CdSe}}^{(L)}}{6\pi\epsilon_0m_ec^3},\\
\Gamma_{0,\mathrm{PbSe}}&=\frac{e^2\omega_0^2f_{\mathrm{PbSe}}^{(M)}}{2\pi\epsilon_0m_ec^3}.
\end{aligned}
\label{eq:gamma_from_f}
\end{equation}
Here the CdSe expression is the $n=1$ limit of the Leistikow relation, while the PbSe expression uses the $n=1$, unit-local-field-factor limit of the Moreels relation. The two quoted oscillator strengths are therefore not inserted into one shared prefactor.

The underlying vacuum dipole-emission law is the same for both materials. We define the equivalent dipole by
\begin{equation}
|\mu_M|^2=\frac{3\pi\epsilon_0\hbar c^3\Gamma_{0,M}}{\omega_0^3}.
\label{eq:mu_from_f}
\end{equation}
For comparison, the common isotropic convention $f_{\mathrm{iso}}=2m_e\omega_0|\mu|^2/(3\hbar e^2)$ gives $\Gamma_0=e^2\omega_0^2f_{\mathrm{iso}}/(2\pi\epsilon_0m_ec^3)$. The CdSe value used here corresponds to $f_{\mathrm{iso}}=f_{\mathrm{CdSe}}^{(L)}/3=0.23$. Using the quoted $0.69$ directly with the $2\pi$ prefactor would instead overestimate the inferred CdSe rate by a factor of three.

These rates provide effective two-level vacuum benchmarks. In particular, the PbSe degeneracy-averaged emission prescription is not a measurement of one selected polarized transition. Neither inferred rate should be identified directly with a lifetime measured in a dielectric host or solvent, where refractive-index and local-field effects may modify the emission.

To quantify the spectral disorder generated by realistic size distributions, we additionally generate $10^4$ independent six-dot realizations for each assumed diameter distribution. Individual diameters are drawn from Gaussian distributions centered at $d=5~\mathrm{nm}$. For CdSe we consider relative standard deviations of $5\%$ and $10\%$ \cite{protiere2011}. For PbSe we use a $7\%$ distribution, consistent with experimentally demonstrated narrow PbSe ensembles \cite{cirloganu2014}, together with a $5\%$ optimistic benchmark.

For every sampled dot, the transition energy is evaluated from the full nonlinear size-dependent relation above. For each six-dot realization we subtract the realization mean and calculate
\begin{equation}
    \sigma_E
    =
    \left[
        \frac{1}{N}
        \sum_i
        \left(
            E_i-\bar{E}
        \right)^2
    \right]^{1/2}.
\end{equation}
The corresponding normalized RMS detuning is
\begin{equation}
    \frac{\sigma_\Delta}{\Gamma_0}
    =
    \frac{\sigma_E}{
        \hbar\Gamma_0
    }.
\label{eq:size_to_detuning}
\end{equation}
This nonlinear Monte Carlo mapping is used for the physical size-distribution comparison rather than a local linearization of $E_X(d)$.

\subsection{Geometry-dependent material landscape}

\label{subsec:design_landscape}

The O-band example considered in Sec.~\ref{subsec:oband} represents one point in a broader geometric design space. We therefore use the universal coordinates introduced in Sec.~\ref{subsec:design_methods}, for which $x_{\mathrm{nn}}=k_0d(1+s/d)$, to map the $N=6$ collective response onto the optical dot size $k_0d$ and normalized surface gap $s/d$.

\begin{figure*}[tbp]
    \centering
    \includegraphics[width=.84\textwidth]
    {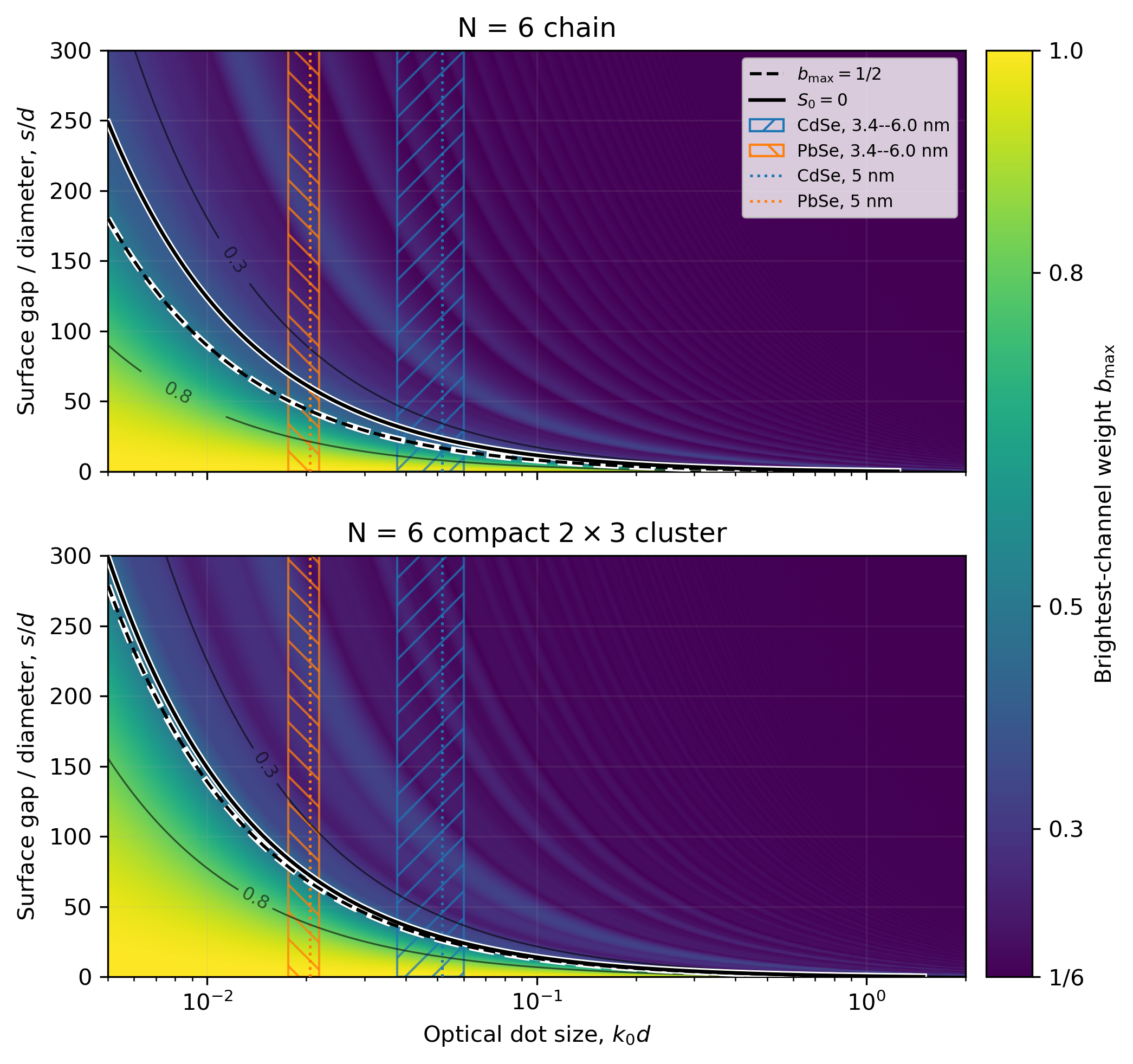}
    \caption{Universal $N=6$ QD design landscape with CdSe and PbSe optical-size bands. The continuous background gives $b_{\max}$ on a $1/6$--$1$ scale; thin labeled contours mark $b_{\max}=0.8$ and $0.3$, the dashed curve marks $b_{\max}=1/2$, and the solid curve marks $S_0=0$. Hatched vertical bands show the $k_0d$ intervals produced by $d=3.4$--$6.0~\mathrm{nm}$ CdSe and PbSe QDs. Dotted vertical lines mark the representative $d=5~\mathrm{nm}$ cases. Because $s/d$ remains an independently selectable geometric parameter, the material overlays are optical-size bands rather than single trajectories. The lower plotting edge $s/d=0$ is simply the touching-dot limit and is not an additional contour.}
\label{fig:material_landscape}
\end{figure*}

For consistency with the generic finite-cluster calculations, the universal landscape assumes transition dipoles perpendicular to the array plane. Figure~\ref{fig:material_landscape} shows the continuous brightest-channel weight for the $N=6$ chain and compact $2\times3$ cluster together with the principal collective-emission boundaries.

The landscape makes the geometric tradeoff transparent. Reducing $k_0d$ permits progressively larger relative separations $s/d$ while retaining the same collective radiative structure. The compact array also tolerates larger separations than the chain, reflecting the larger values of $x_{\mathrm{nn}}$ at its principal boundaries. At the touching-dot limit, the $b_{\max}=1/2$ and $S_0=0$ boundaries occur at $k_0d\simeq0.906$ and $1.248$ for the $N=6$ chain and at $1.399$ and $1.498$ for the compact array.

To connect this dimensionless landscape to specific semiconductor systems, we next map representative CdSe and PbSe QDs onto the same coordinates. We use the CdSe first-exciton sizing relation of Yu \textit{et al.} \cite{yu2003} and the PbSe size--energy relation described in Ref.~\cite{kyobe2016}, as detailed in Sec.~\ref{subsec:material_methods}. Figure~\ref{fig:material_landscape} shows the optical-size intervals produced by diameters $d=3.4$--$6.0~\mathrm{nm}$.

The two materials occupy substantially different optical-size ranges despite their comparable physical dimensions. At $d=5~\mathrm{nm}$, the adopted relations give $\lambda_0\simeq608.8~\mathrm{nm}$ and $k_0d\simeq0.0516$ for CdSe, compared with $\lambda_0\simeq1535~\mathrm{nm}$ and $k_0d\simeq0.0205$ for PbSe. The longer PbSe wavelength therefore places the material farther to the left in the universal landscape and permits larger physical separations at fixed collective-emission boundary.

For example, for the $N=6$ compact array at $d=5~\mathrm{nm}$, the $b_{\max}=1/2$ boundary corresponds to a surface-to-surface separation of approximately $131~\mathrm{nm}$ for CdSe but approximately $337~\mathrm{nm}$ for PbSe. Purely from the standpoint of free-space geometry, the longer-wavelength PbSe system is therefore substantially less restrictive.

\subsection{Room-temperature colloidal constraints}
\label{subsec:colloidal_constraints}

Favorable geometric placement does not by itself establish experimental realizability. In colloidal QD ensembles, spectral inhomogeneity and optical dephasing introduce frequency scales that must be compared directly with the bare free-space radiative rate $\Gamma_0$.

Using the source-specific rate conventions in Sec.~\ref{subsec:material_methods}, the representative $d=5~\mathrm{nm}$ radiative rates are $\Gamma_0=4.14\times10^7~\mathrm{s}^{-1}$ for CdSe and $7.41\times10^6~\mathrm{s}^{-1}$ for PbSe. The corresponding inferred vacuum radiative lifetimes are approximately $24.16~\mathrm{ns}$ and $135~\mathrm{ns}$, respectively. The smaller PbSe rate converts a given absolute energy spread into a larger normalized detuning.

We first determine how much static spectral disorder can be tolerated by the representative $N=6$ geometries. For the linear chain, the excess peak enhancement is reduced to $50\%$ of its ideal value at approximately $\sigma_\Delta=9.6\,\Gamma_0$ for CdSe and $9.9\,\Gamma_0$ for PbSe, while the corresponding $10\%$-retention thresholds are approximately $59\,\Gamma_0$ and $61\,\Gamma_0$. The compact array is somewhat more sensitive, with $50\%$-retention thresholds near $7.0\,\Gamma_0$ and $10\%$-retention thresholds near $45\,\Gamma_0$ for both materials.

Pure dephasing suppresses the collective enhancement more efficiently than static detuning. For the chain, the $50\%$-retention condition occurs at $\gamma_\phi/\Gamma_0\simeq2.8$--$2.9$, with only $10\%$ of the ideal excess remaining by $\gamma_\phi/\Gamma_0\simeq23$--$24$. For the compact array, the corresponding thresholds are approximately $2.2$ and $18.4$, respectively. The similarity between CdSe and PbSe in these dimensionless thresholds reflects the fact that the finite-cluster dynamics are governed primarily by the normalized detuning and dephasing strengths.

The normalized disorder tolerances become far more restrictive when translated into realistic QD size variations. For CdSe we consider diameter distributions with relative standard deviations of $5\%$ and $10\%$, consistent with narrow colloidal CdSe ensembles \cite{protiere2011}. For PbSe we use the experimentally demonstrated $7\%$ dispersion \cite{cirloganu2014}, together with a narrower $5\%$ case as an optimistic benchmark. The full nonlinear size-dependent transition relation is evaluated for $10^4$ independent six-dot realizations of each distribution.

For CdSe, the resulting median six-dot RMS detuning is approximately $5.22\times10^5\,\Gamma_0$ for the $5\%$ diameter distribution and $1.06\times10^6\,\Gamma_0$ for the $10\%$ distribution. For PbSe, the corresponding values are approximately $4.5\times10^6\,\Gamma_0$ for the optimistic $5\%$ case and $6.3\times10^6\,\Gamma_0$ for the experimentally representative $7\%$ distribution. These values exceed the estimated $10\%$-retention thresholds of only approximately $45$--$61\,\Gamma_0$ by several orders of magnitude.

\begin{figure*}[tbp]
    \centering
    \includegraphics[width=.98\textwidth]
    {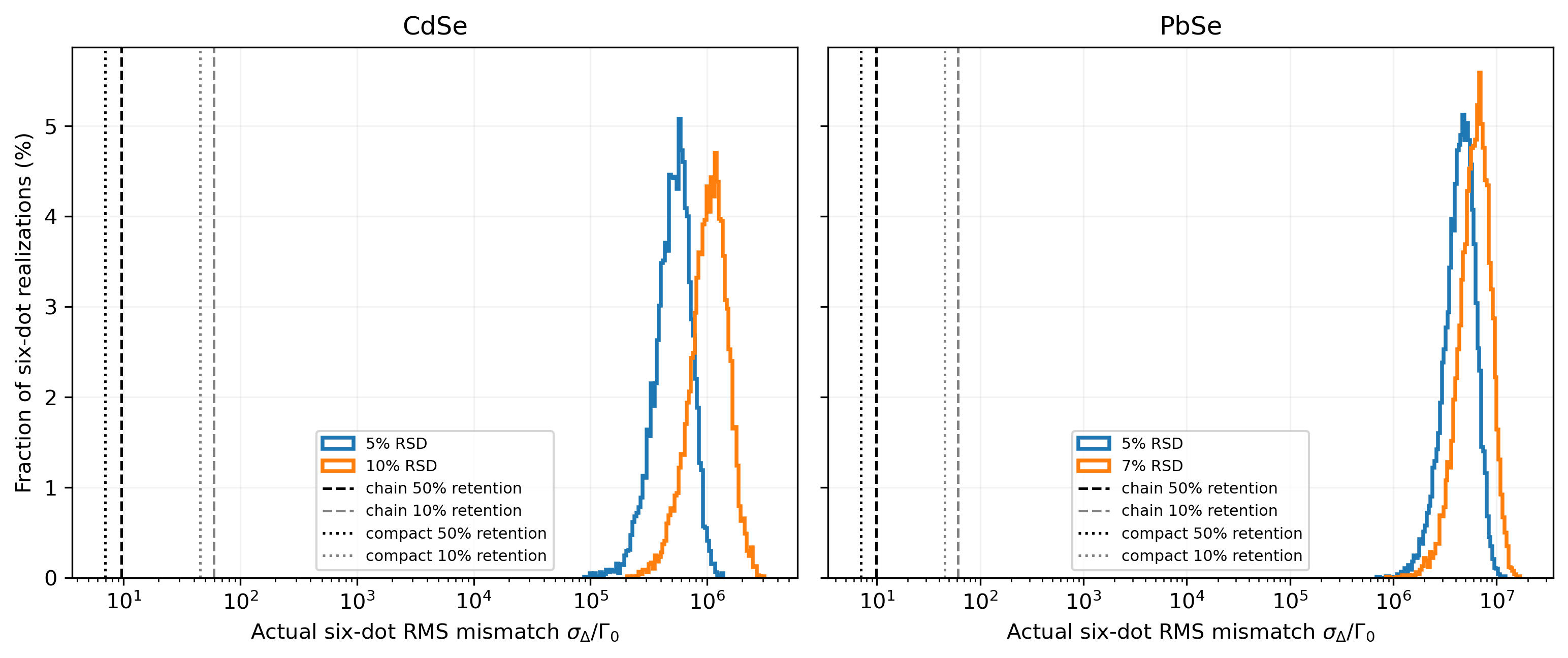}
    \caption{Spectral inhomogeneity produced by representative physical size distributions of six-dot CdSe and PbSe arrays. Histograms show the fraction of the $10^4$ six-dot realizations in each RMS transition-frequency-mismatch bin. Vertical lines mark the estimated static-disorder thresholds at which $50\%$ and $10\%$ of the ideal excess collective peak enhancement remains for the linear and compact $N=6$ geometries.}
\label{fig:colloidal_mismatch}
\end{figure*}

Figure~\ref{fig:colloidal_mismatch} compares the size-induced spectral mismatch with the estimated static-disorder retention thresholds of the two $N=6$ geometries. None of the $10^4$ sampled arrays in any of the four size-distribution ensembles falls within the benchmark $10\%$-retention RMS window.

None of the $10^4$ sampled arrays in any of the four size-distribution ensembles falls within even the $10\%$-retention disorder window for either geometry. The geometric advantage of the longer PbSe wavelength therefore does not translate into greater tolerance to realistic size dispersion. Because the bare PbSe radiative linewidth is narrower, a given absolute transition-energy variation instead corresponds to an even larger value of $\sigma_\Delta/\Gamma_0$.

The pure-dephasing calculation leads to the same qualitative conclusion. Retaining half of the ideal collective enhancement requires only $\gamma_\phi/\Gamma_0\simeq2$--$3$, depending on geometry, whereas retaining even $10\%$ requires $\gamma_\phi/\Gamma_0\lesssim18$--$24$. Room-temperature single-dot optical broadening has been reported in both colloidal CdSe-based and lead-chalcogenide QDs \cite{wolf2014,krishnamurthy2021}; relative to the bare radiative scales considered here, ordinary room-temperature samples therefore lie well outside the coherence window required by the present free-space model.

The room-temperature colloidal limitation is consequently not primarily geometric. The free-space design landscape permits physically reasonable emitter separations, particularly for PbSe, but the required spectral uniformity and optical coherence are far more demanding. Reducing the physical separation alone cannot compensate for size-induced inhomogeneity or homogeneous broadening that exceeds the collective-emission tolerance by many orders of magnitude.

The contrast with the cryogenic O-band architecture is instructive. Both systems are governed by the same free-space Green-tensor dynamics, but favorable geometric placement is only the first requirement. A viable semiconductor implementation must also provide sufficiently homogeneous transition frequencies and optical coherence on the scale set by the bare radiative decay. Narrow cryogenic linewidths and active spectral tuning have been demonstrated in epitaxial III--V QD platforms \cite{grim2019,albrechtsen2026}. In the O-band architecture considered here, these capabilities are combined with favorable optical spacing, and the compact $N=6$ geometry retains approximately $82.5\%$ of its ideal excess peak enhancement under the conservative dephasing-and-mismatch benchmark.

\section{Cryogenic O-band benchmark}
\label{subsec:oband}

\subsection{Geometry and polarization}

We next ask whether the collective-emission regimes identified above can be accessed in a realistic semiconductor QD array. As a representative architecture, we consider cryogenic epitaxial InAs/InGaAs/GaAs QDs operating near the O band, with nominal transition wavelength $\lambda_0=1.3~\mu\mathrm{m}$, consistent with demonstrated site-controlled structures at this wavelength \cite{maier2014}. We take a nearest-neighbor center-to-center spacing $a=200~\mathrm{nm}$, a pitch demonstrated in dense site-controlled III--V QD arrays \cite{surrente2017}. These parameters correspond to $x_{\mathrm{nn}}\simeq0.967$. Our calculation retains the vacuum Green tensor and does not model the dielectric environment of embedded III--V dots.

Unlike the generic calculations above, which assume transition dipoles perpendicular to the array plane, the relevant optical transitions in self-assembled III--V QDs are predominantly polarized in the plane of the structure \cite{silverman2003}. We therefore evaluate both orthogonal in-plane dipole orientations.

\begin{figure*}[tbp]
    \centering
    \includegraphics[width=.92\textwidth]
    {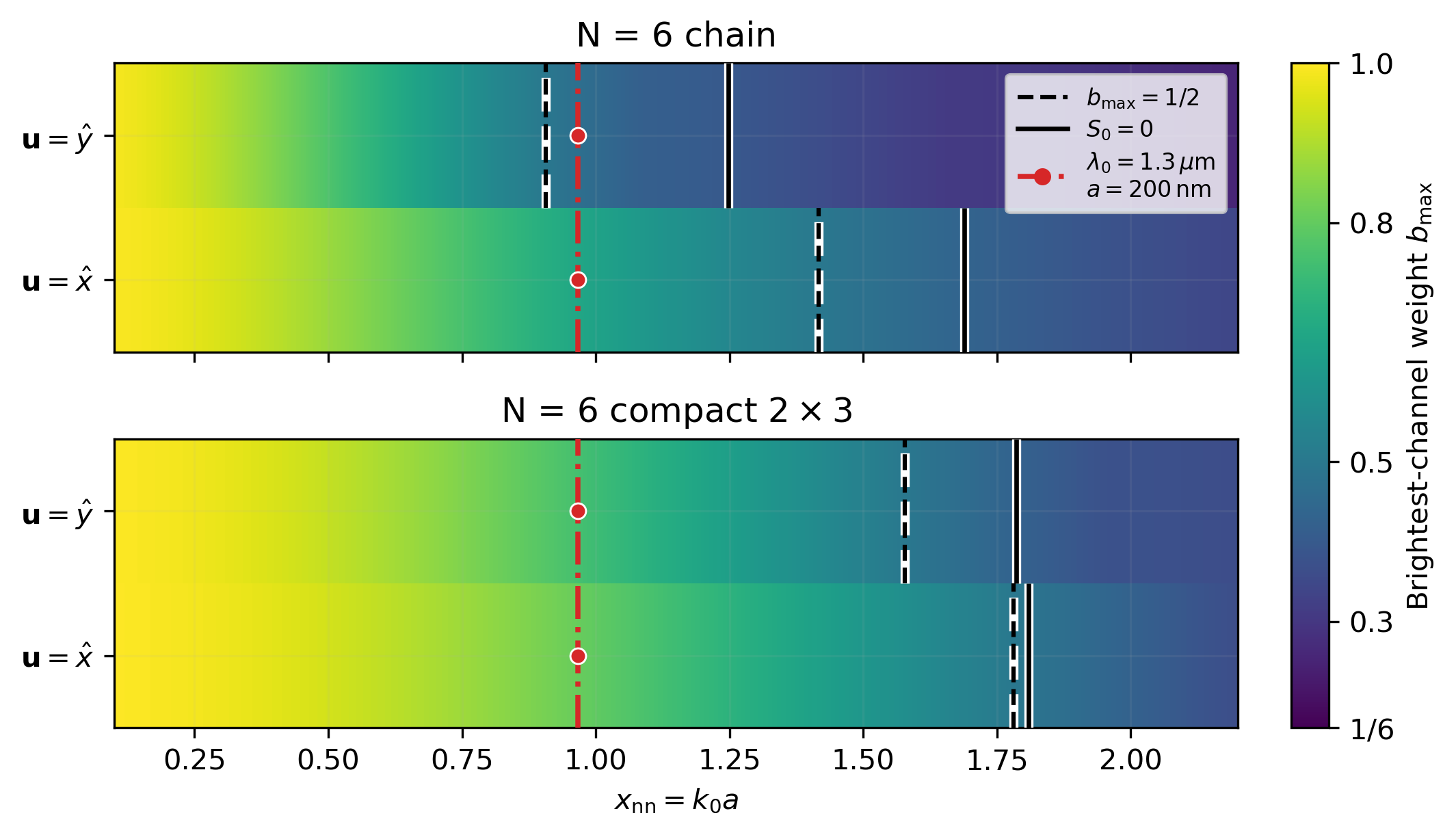}
    \caption{Polarization-dependent collective-emission landscape for the proposed $N=6$ O-band linear chain and compact $2\times3$ cluster. Color denotes the brightest-channel radiative weight $b_{\max}$. The lower end of the shared color scale, $b_{\max}=1/N=1/6$, is the independent-emitter limit, while $b_{\max}\rightarrow1$ corresponds to concentration of the radiative weight in a single bright collective channel. Dashed lines mark $b_{\max}=1/2$, solid lines mark $S_0=0$, and the red dash-dotted line marks the proposed geometry with $\lambda_0=1.3~\mu\mathrm{m}$ and $a=200~\mathrm{nm}$, corresponding to $x_{\mathrm{nn}}\simeq0.967$. The two rows show the in-plane orientations $\mathbf{u}=\hat{\mathbf{x}}$ and $\mathbf{u}=\hat{\mathbf{y}}$.}
\label{fig:oband_regimes}
\end{figure*}

Figure~\ref{fig:oband_regimes} shows the resulting polarization-dependent $b_{\max}$ landscapes. At $x_{\mathrm{nn}}\simeq0.967$, the linear chain is bright-dominated when the transition dipole is oriented along the chain axis but lies in the multichannel regime for the transverse orientation. The compact $2\times3$ array remains bright-dominated for both in-plane orientations.

The corresponding radiative diagnostics quantify this polarization dependence. For the linear chain with the dipole oriented along the chain axis, $b_{\max}=0.660$ and $S_0=1.133$, giving an ideal peak emission rate $D_{\mathrm{peak}}=1.096$. The transverse orientation produces the weaker peak $D_{\mathrm{peak}}=1.018$. For the compact array, the two in-plane orientations yield $D_{\mathrm{peak}}=1.222$ and $1.168$, with the strongest response obtained for $\mathbf{u}=\hat{\mathbf{x}}$.

\subsection{Coherence and residual spectral mismatch}

We next test whether this enhancement survives experimentally relevant loss of optical coherence and residual spectral mismatch. Using the conservative O-band coherence benchmark developed in Appendix~\ref{subsec:oband_methods}, we take $\gamma_\phi/\Gamma_0=0.324$. This corresponds to a homogeneous linewidth $\Gamma_{\mathrm{hom}}/\Gamma_0=1.648$. As a separate conservative tuning stress test, we additionally take the RMS static mismatch to equal one full homogeneous linewidth, $\sigma_\Delta=1.648\,\Gamma_0$. The latter is a model benchmark rather than an assumed experimentally demonstrated six-dot tuning precision.

\begin{figure*}[tbp]
\centering
\includegraphics[width=.84\textwidth]{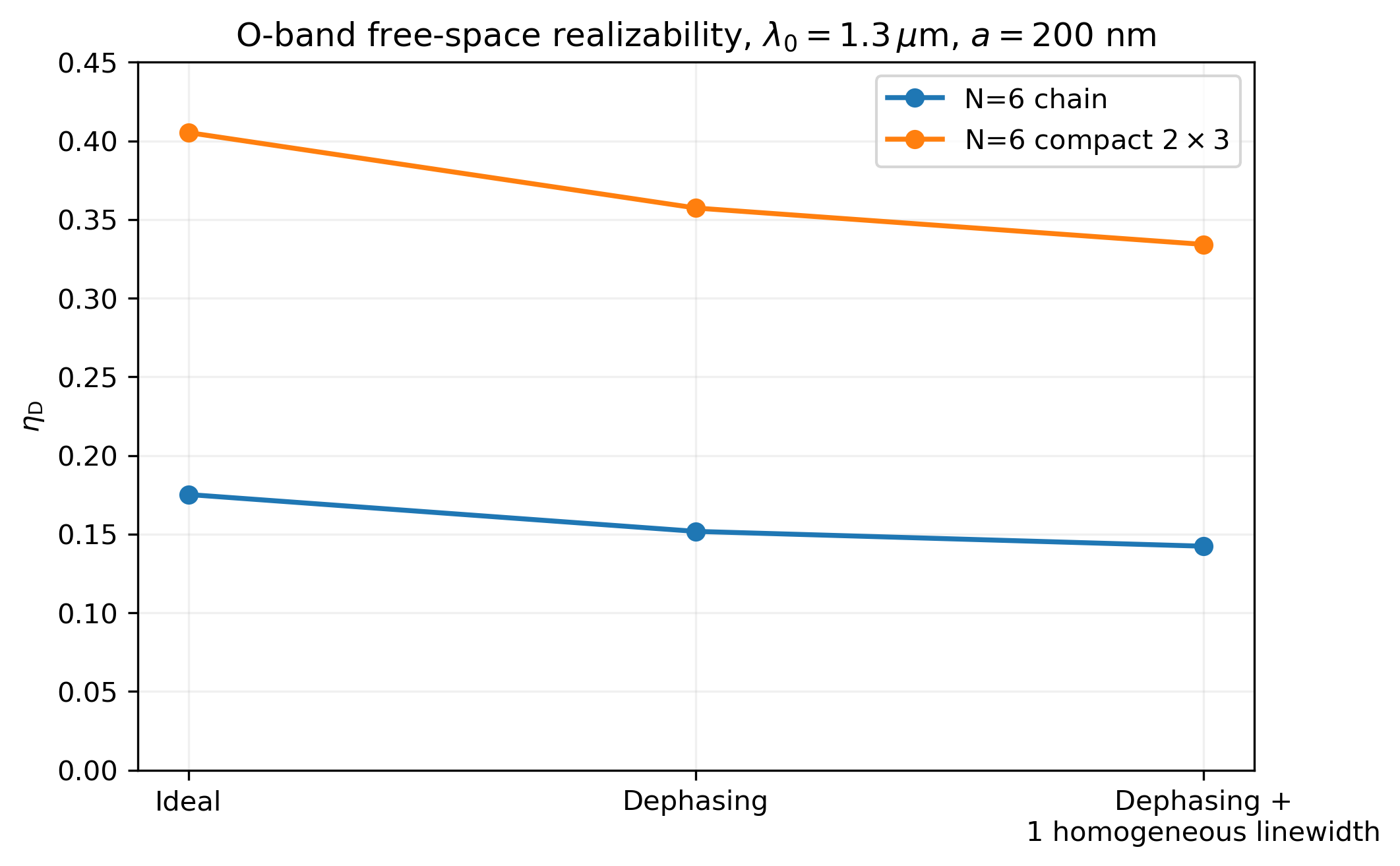}
\caption{Three-stage O-band coherence stress test for the preferred in-plane polarization. The Dicke-normalized excess enhancement $\eta_D$ is shown for the ideal array, the array with conservative pure dephasing $\gamma_\phi/\Gamma_0=0.324$, and the array with both pure dephasing and an RMS static mismatch equal to one homogeneous linewidth, $\sigma_\Delta=1.648\,\Gamma_0$. Results are shown for the $N=6$ linear chain and compact $2\times3$ array.}
\label{fig:oband_robustness}
\end{figure*}

Figure~\ref{fig:oband_robustness} summarizes the resulting three-stage realizability test for the preferred in-plane polarization. For the linear chain, pure dephasing reduces the ideal peak from $D_{\mathrm{peak}}=1.096$ to $1.083$, while the combined dephasing-and-mismatch case gives $D_{\mathrm{peak}}=1.078$. For the compact array, the corresponding values are $1.222$, $1.196$, and $1.183$.

Measured relative to the excess peak emission above $D=1$, the combined nonideal cases retain approximately $81\%$ of the ideal enhancement for the chain and $82.5\%$ for the compact array.

Using the same inferred bare-emitter lifetime range $T_1\simeq0.75$--$1.5~\mathrm{ns}$, the combined calculation gives $t_{\mathrm{peak}}\simeq0.10$--$0.20~\mathrm{ns}$ for the chain and $0.12$--$0.25~\mathrm{ns}$ for the compact array, with corresponding peak photon-emission rates of approximately $4.3$--$8.6\times10^9~\mathrm{s}^{-1}$ and $4.7$--$9.5\times10^9~\mathrm{s}^{-1}$, respectively. This bare-lifetime range is also consistent with low-temperature photoluminescence decay times of approximately $1.2~\mathrm{ns}$ reported for $1.3~\mu\mathrm{m}$ InAs/InGaAs QDs \cite{fiore2000}.

Thus the compact geometry combines a comparatively large ideal enhancement with modest degradation under the conservative coherence and tuning benchmark. The required ingredients have been demonstrated separately in III--V QD platforms, including site-controlled O-band emission, $200~\mathrm{nm}$ site-controlled pitches, and near-transform-limited O-band coherence \cite{maier2014,surrente2017,albrechtsen2026}.

\section{Discussion}

\label{sec:discussion}

The results establish a simple but consequential distinction in the design of finite superradiant emitter arrays. Favorable optical spacing is necessary for collective emission, but it does not by itself determine whether a finite array exhibits a useful superradiant burst. The collective decay spectrum and the early-time buildup of correlations provide complementary information: $b_{\max}$ measures how strongly the available radiative weight is concentrated in the brightest collective mode, whereas $S_0$ determines whether the emission rate initially increases from the fully inverted state. The separation between the $b_{\max}=1/2$ and $S_0=0$ boundaries therefore exposes a finite-cluster regime in which superradiant enhancement survives even after the decay ceases to be dominated by a single bright mode. The choice $b_{\max}=1/2$ should not be interpreted as a universal phase boundary; rather, it provides a useful spectral crossover that makes the redistribution of radiative weight quantitative. This collective-mode perspective complements earlier work showing that interference in ordered emitter arrays can generate strongly modified bright, subradiant, and selectively radiant states \cite{asenjogarcia2017}.

Geometry controls how rapidly this redistribution occurs. For the emitter numbers studied here, the compact arrays preserve both a dominant bright channel and a positive initial emission-rate slope to larger optical separations than the corresponding chains. Expressing the result in the coordinates $k_0d$ and $s/d$ makes this statement independent of a particular semiconductor: once an allowed value of $x_{\rm nn}$ is known, the same collective-emission boundary can be translated into a physical dot diameter, wavelength, and surface separation. This mapping also reveals why long-wavelength emitters appear particularly attractive from a purely geometric perspective. PbSe quantum dots, for example, possess strongly size-tunable infrared optical transitions \cite{wehrenberg2002}. At $d=5$~nm, the present mapping places the $b_{\max}=1/2$ boundary of the compact $N=6$ array at a surface separation of approximately 337~nm for PbSe, compared with approximately 131~nm for CdSe. The longer PbSe transition wavelength therefore relaxes the geometric packing requirement substantially.

The material comparison also shows, however, why geometry alone is an incomplete design criterion. Once spectral disorder is expressed relative to the bare radiative rate $\Gamma_0$, the apparent advantage of PbSe is reversed. The exact six-emitter calculations tolerate static RMS detunings of only order $10\Gamma_0$ before a substantial fraction of the collective enhancement is lost, whereas realistic CdSe and PbSe diameter distributions generate normalized mismatch scales with median values ranging from approximately $5.2\times10^5$ to $6.3\times10^6$ in units of $\Gamma_0$. The effect is especially severe for PbSe because its smaller bare radiative rate converts a given absolute transition-energy variation into a larger normalized detuning. Thus, long wavelength increases the range over which the electromagnetic coupling is favorable while simultaneously placing greater demands on spectral uniformity when the oscillator strength produces a narrow bare radiative linewidth.

This conclusion should not be interpreted as excluding cooperative emission from colloidal quantum-dot systems. Superfluorescent emission has been observed experimentally in highly ordered lead-halide perovskite quantum-dot superlattices \cite{raino2018}, demonstrating that nanocrystal assemblies can enter a cooperative-emission regime when the required ordering and coherence are achieved. Likewise, cavity-based schemes can use reservoir engineering and dynamic modulation to mitigate spectral inhomogeneity \cite{white2022}. The present result is more specific: for few-emitter CdSe and PbSe clusters interacting through the free-space electromagnetic field, ordinary room-temperature size dispersion overwhelms the collective-emission tolerance by several orders of magnitude. Reducing the emitter separation cannot compensate for that spectral mismatch.

The cryogenic O-band architecture illustrates the complementary situation in which favorable geometry and optical coherence can occur together. At $\lambda_0=1.3~\mu{\rm m}$ and a 200-nm pitch, the compact $2\times3$ array remains in the bright-dominated regime for both orthogonal in-plane dipole orientations, whereas the chain is substantially more sensitive to polarization. More importantly, the compact cluster retains approximately 82.5\% of its ideal excess peak enhancement when the conservative pure-dephasing benchmark $\gamma_\phi/\Gamma_0=0.324$ is combined with an RMS static mismatch of one homogeneous linewidth, $\sigma_\Delta/\Gamma_0=1.648$. Near-transform-limited O-band coherence \cite{albrechtsen2026} and active spectral tuning \cite{grim2019,hallett2026} have been demonstrated independently in epitaxial quantum-dot platforms. The combined calculation should nevertheless be regarded as an experimentally motivated stress test rather than as evidence that the full six-dot parameter set has already been realized simultaneously. In particular, the assumed static mismatch is a model benchmark and not a measured six-emitter tuning precision. Achieving and maintaining resonance across the complete cluster remains a central experimental requirement.

Several approximations define the scope of these conclusions. Each quantum dot is represented by a selected two-level optical transition, whereas real semiconductor nanocrystals possess a richer excitonic spectrum; this is well established, for example, in size-dependent spectroscopy of CdSe quantum dots \cite{norris1996}. The model also assumes fixed emitter positions and dipole orientations, a Markovian electromagnetic reservoir, and free-space propagation. Position disorder, polarization fine structure, spectral diffusion, phonon-assisted dynamics, nonradiative loss, and structured photonic environments can therefore introduce additional scales not captured by the present calculations. In particular, cavities and waveguides alter both the radiative rate and the electromagnetic Green tensor and require a corresponding extension of the design map. Finally, the exact density-matrix propagation used here is restricted to finite clusters. The present small-$N$ solutions can therefore also serve as benchmarks for scalable collective-mode, cumulant, or trajectory methods aimed at substantially larger arrays.

Taken together, these results separate two requirements that are often conflated in discussions of solid-state superradiance. Subwavelength optical geometry determines whether a structure lies in a region capable of supporting collective decay eigenmodes, whereas homogeneous linewidth, detuning, and dephasing govern whether a given material platform can coherently access those channels. Treating these requirements independently provides a direct theoretical bridge from the free-space Green tensor to experimentally testable physical bound for finite solid state quantum emitter arrays.

\section{Conclusion}
\label{sec:conclusion}

We have developed an exact open-quantum-system framework that connects the collective radiative spectrum of quantum emitters directly to experimentally interpretable design parameters. Exact density matrix calculations for linear and compact arrays with $N=4$, $6$, and $8$ emitters show that the loss of single-channel dominance and the vanishing of an initially increasing emission rate are distinct dynamical crossovers. Their separation gives rise to a multichannel superradiant regime in which cooperative enhancement persists despite redistribution of radiative weight away from the brightest collective mode.

Mapping these dynamical boundaries onto the quantum-dot coordinates $k_0 d$ and $s/d$ effectively decouples geometric accessibility from material-specific decoherence constraints. While long transition wavelengths  substantially relax the required physical spacing, as illustrated by PbSe, realistic room-temperature CdSe and PbSe size distributions generate spectral mismatch far beyond the free-space collective-emission tolerance. In contrast, an experimentally motivated cryogenic O-band architecture combines favorable subwavelength optical spacing with sufficiently narrow linewidths that a compact six-dot array retains approximately $82.5\%$ of its ideal excess peak enhancement under the conservative nonideal benchmark considered here.

The resulting physical criterion is therefore twofold: subwavelength optical spacing determines where collective emission is structurally possible, while normalized spectral disorder and dephasing govern whether that regime is physically accessible. This clear separation provides a quantitative framework for engineering few-emitter solid-state quantum-optical platforms and for identifying the precise material and coherence thresholds required to transition from favorable geometry to observable free-space superradiance in scalable quantum architectures.

\begin{acknowledgments}
N.Q.H. is thankful for financial support from grant RCG23-007 (WVURC-MURC 23-049).
\end{acknowledgments}

\clearpage
\appendix
\section{Free-space couplings}
\label{app:free_space_couplings}

The vacuum-mediated coherent and dissipative couplings, $\Omega_{ij}$ and $\Gamma_{ij}$, respectively, are described within the Lehmberg formalism \cite{lehmberg1970a,lehmberg1970b}, and are determined by the free-space electromagnetic dyadic Green tensor \cite{novotny2012,asenjogarcia2017,masson2020}. For $i\neq j$, they may be written compactly as
\begin{equation}
    \Omega_{ij}-\frac{i}{2}\Gamma_{ij}
    =
    -\frac{\mu_0\omega_0^2}{\hbar}
    \boldsymbol{\mu}_i^{\,*}\cdot
    \mathbf{G}_0(\mathbf{r}_i,\mathbf{r}_j;\omega_0)
    \cdot\boldsymbol{\mu}_j .
\label{eq:complex_coupling}
\end{equation}
Here $\mathbf{G}_0$ is the free-space dyadic Green tensor. The real part of Eq.~(\ref{eq:complex_coupling}) gives the coherent dipole--dipole interaction $\Omega_{ij}$, while the imaginary part determines the collective radiative decay rate $\Gamma_{ij}$. The diagonal decay rate is $\Gamma_{ii}=\Gamma_0$, where $\Gamma_0$ is the spontaneous radiative decay rate of an isolated emitter in vacuum. The single-emitter Lamb shift is absorbed into the definition of $\omega_0$.

In free space, the couplings between identical emitters depend on the dimensionless separation $\xi_{ij}=k_0r_{ij}$, where $k_0=\omega_0/c=2\pi/\lambda_0$, and on the orientation of the transition dipole relative to $\mathbf{r}_{ij}=\mathbf{r}_i-\mathbf{r}_j$. Defining $c_{ij}=\hat{\mathbf{u}}\cdot\hat{\mathbf{r}}_{ij}$, the normalized dissipative and coherent couplings for $i\neq j$ are
\begin{align}
    \frac{\Gamma_{ij}}{\Gamma_0}
    =
    \frac{3}{2}
    \Bigg\{
    &(1-c_{ij}^{2})\frac{\sin\xi_{ij}}{\xi_{ij}}
    \nonumber\\
    &+
    (1-3c_{ij}^{2})
    \left[
        \frac{\cos\xi_{ij}}{\xi_{ij}^{2}}
        -
        \frac{\sin\xi_{ij}}{\xi_{ij}^{3}}
    \right]
    \Bigg\},
\label{eq:gammaij}
\end{align}
and
\begin{align}
    \frac{\Omega_{ij}}{\Gamma_0}
    =
    -\frac{3}{4}
    \Bigg\{
    &(1-c_{ij}^{2})\frac{\cos\xi_{ij}}{\xi_{ij}}
    \nonumber\\
    &-
    (1-3c_{ij}^{2})
    \left[
        \frac{\sin\xi_{ij}}{\xi_{ij}^{2}}
        +
        \frac{\cos\xi_{ij}}{\xi_{ij}^{3}}
    \right]
    \Bigg\},
\label{eq:omegaij}
\end{align}
respectively, for identical linearly polarized transition dipoles.

\section{O-band parameter and coherence conversions}

\label{subsec:oband_methods}

As a representative epitaxial architecture, we consider InAs/InGaAs/GaAs QDs emitting near $\lambda_0=1.3~\mu\mathrm{m}$ \cite{maier2014} with a nearest-neighbor center-to-center pitch $a=200~\mathrm{nm}$ \cite{surrente2017}. These parameters correspond to
\begin{equation}
    x_{\mathrm{nn}}
    =
    \frac{2\pi a}{\lambda_0}
    \simeq
    0.967 .
\end{equation}
Because the relevant III--V QD transitions are predominantly in-plane polarized \cite{silverman2003}, both $\hat{\mathbf{u}}=\hat{\mathbf{x}}$ and $\hat{\mathbf{u}}=\hat{\mathbf{y}}$ are evaluated explicitly for the chain and compact $2\times3$ array.

The nonideal O-band calculation uses a pure-dephasing scale inferred from near-transform-limited resonance-fluorescence measurements of waveguide-integrated O-band QDs \cite{albrechtsen2026}. Denoting the measured resonance-fluorescence FWHM by $\Delta\nu_{\mathrm{RF}}$ and the lifetime-limited FWHM by $\Delta\nu_{\mathrm{TL}}$, the linewidth convention of Eq.~(\ref{eq:homogeneous_linewidth}) gives
\begin{equation}
    \frac{\gamma_\phi}{\Gamma_{\mathrm{wg}}}
    =
    \frac{1}{2}
    \left(
        \frac{
            \Delta\nu_{\mathrm{RF}}
        }{
            \Delta\nu_{\mathrm{TL}}
        }
        -1
    \right),
\label{eq:oband_dephasing}
\end{equation}
where $\Gamma_{\mathrm{wg}}$ denotes the Purcell-enhanced radiative decay rate in the waveguide structure. Using $\Delta\nu_{\mathrm{RF}}\simeq1.15~\mathrm{GHz}$ and $\Delta\nu_{\mathrm{TL}}\simeq1.08~\mathrm{GHz}$ gives
\begin{equation}
    \frac{\gamma_\phi}{\Gamma_{\mathrm{wg}}}
    \simeq
    0.0324 .
\end{equation}

The same experiment corresponds to a waveguide-integrated lifetime of approximately $150~\mathrm{ps}$ and a moderate Purcell enhancement $F_P\simeq5$--$10$. Interpreting $\Gamma_{\mathrm{wg}}\simeq F_P\Gamma_0$ gives a corresponding bare radiative lifetime
\begin{equation}
    \Gamma_0^{-1}
    \simeq
    0.75\text{--}1.5~\mathrm{ns}.
\end{equation}
Assuming that the absolute pure-dephasing rate is not itself Purcell-enhanced,
\begin{equation}
    \frac{\gamma_\phi}{\Gamma_0}
    =
    F_P
    \frac{\gamma_\phi}{\Gamma_{\mathrm{wg}}}
    \simeq
    0.162\text{--}0.324 .
\end{equation}
We adopt the upper value,
\begin{equation}
    \frac{\gamma_\phi}{\Gamma_0}
    =
    0.324 ,
\end{equation}
as a conservative coherence benchmark. Equation~(\ref{eq:homogeneous_linewidth}) then gives
\begin{equation}
    \frac{\Gamma_{\mathrm{hom}}}{\Gamma_0}
    =
    1
    +
    2\frac{\gamma_\phi}{\Gamma_0}
    =
    1.648 .
\end{equation}

For the combined nonideal stress test, we additionally impose an RMS static mismatch equal to one full homogeneous linewidth,
\begin{equation}
    \frac{\sigma_\Delta}{\Gamma_0}
    =
    1.648 .
\label{eq:oband_static_benchmark}
\end{equation}
This value is a deliberately conservative model benchmark for a spectrally tuned six-dot array; it is not interpreted as a measured six-dot tuning precision. The ideal, pure-dephasing-only, and combined dephasing-plus-static-mismatch cases are then propagated with the same full $N=6$ Lindblad dynamics described above.

\section{Derivation of the initial emission-rate slope}

\label{app:initial_slope}

Here we derive the short-time slope of the normalized emission rate given in Eq.~(\ref{eq:initial_slope}). The derivation is exact for the fully inverted initial state and follows directly from the collective master equation, Eq.~(\ref{eq:master}) \cite{robicheaux2021,masson2022,rubiesbigorda2023}.

We introduce the pair correlation
\begin{equation}
    C_{ij}(t)
    =
    \left\langle
    \sigma_i^{+}\sigma_j^{-}
    \right\rangle .
\label{eq:app_Cij}
\end{equation}
Using the normalized emission rate defined in Eq.~(\ref{eq:D}) and the dimensionless time $\tau=\Gamma_0 t$, differentiation gives
\begin{equation}
    \frac{dD}{d\tau}
    =
    \frac{1}{N}
    \sum_{i,j}
    \mathsf{G}_{ij}
    \frac{dC_{ij}}{d\tau}.
\label{eq:app_dD_general}
\end{equation}

For the fully inverted product state of Eq.~(\ref{eq:initial}), the initial correlations satisfy
\begin{equation}
    C_{ij}(0)=\delta_{ij},
    \qquad
    \langle n_i\rangle_0=1,
    \qquad
    \langle n_i n_j\rangle_0=1
    \quad (i\neq j),
\label{eq:app_initial_values}
\end{equation}
where $n_i=\sigma_i^{+}\sigma_i^{-}$.

For the diagonal terms, $C_{ii}=\langle n_i\rangle$. The equation of motion for the excited-state population contains the isolated-emitter decay $-\Gamma_0\langle n_i\rangle$ plus terms proportional to off-diagonal correlations \cite{rubiesbigorda2023}. Since all off-diagonal correlations vanish at $t=0$,
\begin{equation}
    \left.
    \frac{dC_{ii}}{dt}
    \right|_0
    =
    -\Gamma_0,
    \qquad
    \left.
    \frac{dC_{ii}}{d\tau}
    \right|_0
    =
    -1.
\label{eq:app_diag_derivative}
\end{equation}

For $i\neq j$, consider first homogeneous emitters, $\Delta_i=0$, without pure dephasing. The exact equation of motion for the pair correlation can be written as
\begin{align}
    \frac{dC_{ij}}{dt}
    ={}&
    -\Gamma_0 C_{ij}
    +
    \frac{\Gamma_{ji}}{2}
    \left(
    4\langle n_i n_j\rangle
    -\langle n_i\rangle
    -\langle n_j\rangle
    \right)
    \nonumber\\
    &+
    i\Omega_{ji}
    \left(
    \langle n_j\rangle-\langle n_i\rangle
    \right)
    +
    \mathcal{S}_{ij},
\label{eq:app_pair_eom}
\end{align}
where $\mathcal{S}_{ij}$ contains terms involving correlations with a third emitter,
\begin{align}
    \mathcal{S}_{ij}
    ={}&
    \sum_{n\neq i,j}
    \left(
    i\Omega_{jn}+\frac{\Gamma_{jn}}{2}
    \right)
    \left\langle
    (2n_j-1)\sigma_i^{+}\sigma_n^{-}
    \right\rangle
    \nonumber\\
    &+
    \sum_{n\neq i,j}
    \left(
    -i\Omega_{ni}+\frac{\Gamma_{ni}}{2}
    \right)
    \left\langle
    (2n_i-1)\sigma_n^{+}\sigma_j^{-}
    \right\rangle .
\label{eq:app_Sij}
\end{align}
Static detuning and the local pure-dephasing model add $[i(\Delta_i-\Delta_j)-2\gamma_\phi]C_{ij}$ to the pair equation. This contribution vanishes at the fully inverted initial state because $C_{ij}(0)=0$ for $i\neq j$, so the initial-slope result also holds in their presence.

At $t=0$, every term in $\mathcal{S}_{ij}$ vanishes because it contains an off-diagonal correlation. In addition, the coherent exchange contribution vanishes because all emitters have equal initial populations, $\langle n_j\rangle_0-\langle n_i\rangle_0=0$. Using Eq.~(\ref{eq:app_initial_values}) in Eq.~(\ref{eq:app_pair_eom}) therefore gives
\begin{align}
    \left.
    \frac{dC_{ij}}{dt}
    \right|_0
    &=
    \frac{\Gamma_{ji}}{2}(4-1-1)
    \nonumber\\
    &=
    \Gamma_{ji},
    \qquad i\neq j.
\end{align}
Hence, in dimensionless time,
\begin{equation}
    \left.
    \frac{dC_{ij}}{d\tau}
    \right|_0
    =
    \mathsf{G}_{ji},
    \qquad i\neq j.
\label{eq:app_offdiag_derivative}
\end{equation}

Substituting Eqs.~(\ref{eq:app_diag_derivative}) and (\ref{eq:app_offdiag_derivative}) into Eq.~(\ref{eq:app_dD_general}) yields
\begin{align}
    \left.
    \frac{dD}{d\tau}
    \right|_0
    &=
    \frac{1}{N}
    \left[
    -\sum_i \mathsf{G}_{ii}
    +
    \sum_{i\neq j}
    \mathsf{G}_{ij}\mathsf{G}_{ji}
    \right]
    \nonumber\\
    &=
    \frac{1}{N}
    \left[
    -N
    +
    \sum_{i\neq j}
    \mathsf{G}_{ij}\mathsf{G}_{ji}
    \right].
\label{eq:app_slope_intermediate}
\end{align}

Since $\mathsf{G}_{ii}=1$,
\begin{align}
    \operatorname{Tr}(\mathsf{G}^{2})
    &=
    \sum_{i,j}
    \mathsf{G}_{ij}\mathsf{G}_{ji}
    \nonumber\\
    &=
    N+
    \sum_{i\neq j}
    \mathsf{G}_{ij}\mathsf{G}_{ji}.
\label{eq:app_trace_identity}
\end{align}
Therefore,
\begin{equation*}
    \left.
    \frac{dD}{d\tau}
    \right|_{\tau=0}
    =
    \frac{
    \operatorname{Tr}(\mathsf{G}^{2})-2N
    }{N}
    ,
\end{equation*}
which reproduces Eq.~(\ref{eq:initial_slope}).

The result has a simple interpretation. The diagonal contribution gives the ordinary initial decay of $N$ independent emitters, whereas the off-diagonal term measures the rate at which collective radiative coupling builds inter-emitter correlations. Positive initial growth therefore occurs if and only if $\operatorname{Tr}(\mathsf{G}^{2})>2N$. The coherent coupling $\Omega_{ij}$ does not enter this initial-time condition for the fully inverted state, although it generally affects the subsequent dynamics and the magnitude and timing of the emission peak.

As checks, independent emitters have $\mathsf{G}=\mathsf{I}$, for which $\operatorname{Tr}(\mathsf{G}^{2})=N$ and $\left.dD/d\tau\right|_0=-1$. In the ideal Dicke limit, $\mathsf{G}_{ij}=1$ for all $i,j$, so $\operatorname{Tr}(\mathsf{G}^{2})=N^2$ and $\left.dD/d\tau\right|_0=N-2$.

\subsection{Finite-size extension for a transverse-dipole chain}
\label{subsec:chain_size_derivation}

For a uniform chain, there are $2(N-m)$ ordered off-diagonal pairs separated by $m$ lattice spacings. With $x_{\mathrm{nn}}=k_0a$ and identical transverse dipoles, their normalized radiative coupling is
\begin{equation}
G_m=\frac{3}{2}\left[\frac{\sin(mx_{\mathrm{nn}})}{mx_{\mathrm{nn}}}+\frac{\cos(mx_{\mathrm{nn}})}{(mx_{\mathrm{nn}})^2}-\frac{\sin(mx_{\mathrm{nn}})}{(mx_{\mathrm{nn}})^3}\right].
\end{equation}
Substitution into the initial-slope expression gives
\begin{equation}
S_0(N)=-1+2\sum_{m=1}^{N-1}\left(1-\frac{m}{N}\right)G_m^2.
\end{equation}
At fixed pitch, wavelength, and dipole orientation, $G_m$ is independent of $N$. Consequently,
\begin{equation}
S_0(N+1)-S_0(N)=\frac{2}{N(N+1)}\sum_{m=1}^{N}mG_m^2\geq0.
\end{equation}
Thus extending this chain cannot decrease its initial emission slope. We evaluate every integer $N$ from $2$ through $256$ on $0.05\leq x_{\mathrm{nn}}\leq2.20$ and refine the first positive-to-nonpositive zero in spacing by scalar root finding. The displayed map starts at $N=3$; the two-emitter chain has no positive initial slope over the scanned spacings. At the fixed spacing $x_{\mathrm{nn}}=1.419$, the first integer with $S_0>0$ is $N=12$. No large-$N$ density-matrix dynamics or peak-height extrapolation is involved.

\clearpage
\bibliographystyle{apsrev4-2}
\bibliography{references}

\end{document}